\documentclass[10pt,aps,prd,twocolumn,floats,floatfix,superscriptaddress,nofootinbib]{revtex4}
\usepackage{amsmath,amssymb,bm,mathtools,mathrsfs}
\usepackage{graphicx}
\usepackage{color}
\usepackage{booktabs}
\usepackage{array}
\usepackage{orcidlink}
\usepackage{hyperref}
\hypersetup{colorlinks=true,linkcolor=blue,citecolor=blue,urlcolor=blue}
\definecolor{revblue}{RGB}{0,45,145}
\newcommand{\cF}{\mathcal{F}}
\newcommand{\cG}{\mathcal{G}}
\newcommand{\cP}{\mathcal{P}}
\newcommand{\cO}{\mathcal{O}}
\newcommand{\cH}{\mathcal{H}}
\newcommand{\epsEH}{\epsilon_{\rm EH}}
\newcommand{\dd}{\mathrm{d}}
\newcommand{\e}{\mathrm{e}}
\newcommand{\ii}{\mathrm{i}}

\begin{document}

\title{{Analytic Admissibility Bounds for Weak-Field-Controlled Euler–Heisenberg–AdS Black-Hole Heat Engines}}

\author{Umair Anwar}
\email{umairanwar559@gmail.com}
\affiliation{Department of Mathematics, COMSATS University Islamabad, Lahore Campus, Lahore-54000, Pakistan}

\author{Abdul Jawad}
\email{abduljawad@cuilahore.edu.pk}
\affiliation{Department of Mathematics, COMSATS University Islamabad, Lahore Campus, Lahore-54000, Pakistan}

\author{Saeed Noori Gashti\orcidlink{0000-0001-7844-2640}}
\email{sn.gashti@du.ac.ir}
\affiliation{School of Physics, Damghan University, P. O. Box 3671641167, Damghan, Iran}
\affiliation{Center for Theoretical Physics, Khazar University 41 Mehseti Street, Baku, AZ1096, Azerbaijan}

\author{Sanjar Shaymatov}
\email{sanjar@astrin.uz}
\affiliation{Institute of Fundamental and Applied Research, National Research University TIIAME, Kori Niyoziy 39, Tashkent 100000, Uzbekistan}
\affiliation{University of Tashkent for Applied Sciences, Str. Gavhar 1, Tashkent 100149, Uzbekistan}

\author{Nurgissa Myrzakulov}
\email{nmyrzakulov@gmail.com}
\affiliation{L. N. Gumilyov Eurasian National University, Astana 010008, Kazakhstan}

\begin{abstract}
We re-examine the electrically charged, asymptotically AdS branch of Einstein-Euler-Heisenberg gravity in a controlled expansion through first order in the nonlinear coupling $b$. We derive the first-order Ricci and Kretschmann invariants and the shifts of the extremal charge and mass at fixed double-root radius. A neutral massless scalar is treated as a test field; its radial potential vanishes at a nonextremal horizon and diverges at the AdS boundary, where the normalizable boundary condition is imposed. In extended thermodynamics, the conjugate to $b$ is included in the first law and Smarr relation. For a rectangular heat-engine cycle, we derive analytic signs for the efficiency responses to both pressures and to $b$. Requiring the local EH expansion parameter to remain bounded over the entire cycle fixes the remaining response: within the controlled domain, increasing $Q^2$ increases the efficiency. We obtain a closed first-order description of the admissible strip: heat-capacity positivity reduces to a finite set of analytic candidates, while temperature positivity is fixed by the lower-pressure, lower-entropy corner. For a representative cycle and the operational tolerance $\epsilon_*=0.05$, the fine-sampled envelope gives $0.1821\lesssim Q/M_{\rm ref}\lesssim0.4780$ and $b/M_{\rm ref}^2\lesssim0.07338$; these are cycle-dependent truncation bounds, not universal constraints. A radial Liouville reduction also defines a coordinate-dependent effective index for the neutral scalar, while the background-metric null orbit admits an analytic first-order shift. These are propagation diagnostics, not an AdS quasinormal spectrum or the characteristic rays of nonlinear electrodynamics. Finally, we compare the flat-space limit with the exact electric branch of the same quartic EH theory. The exact solution reproduces the linear lapse and fixes the leading omitted term to $b^2Q^6/(36r^{10})$; for the exterior domain and couplings examined, the numerical residual differs from this term by at most $3.7\%$.
\end{abstract}

\maketitle
\tableofcontents
\section{Introduction}

Black holes represent some of the most intriguing solutions to
Einstein's field equations of General Relativity . Since its
formulation, general relativity has undergone extensive observational and
experimental scrutiny across a broad spectrum of gravitational
environments, ranging from weak-field to strong-field regimes, with
its theoretical predictions demonstrating remarkable agreement with
observations. Several classical phenomena provide compelling
evidence for its validity, including the gravitational deflection of
light by massive objects \cite{11p5, 12p5}, the anomalous perihelion
precession of Mercury \cite{13p5}, and the gravitational redshift of
electromagnetic radiation \cite{14p5}. The Shapiro time delay
constitutes another fundamental prediction of general relativity and has become an important tool in astrophysical investigations, particularly in
pulsar timing and high-precision tests of gravitational theories
\cite{15p5, 16p5}. Beyond these well-established tests, the Shirokov
effect represents a relatively unexplored prediction of relativistic
gravity. Despite receiving limited attention in the literature,
recent investigations have highlighted its potential relevance to
space navigation, relativistic astrometry, and other emerging areas
of space research \cite{17p5}-\cite{23p5}.

Black holess embedded in galactic dark matter halos provide a valuable
framework for investigating the interplay between nonbaryonic matter
and strong gravitational fields, while offering the possibility of
probing the underlying properties of dark matter through
gravitational observables. Within the standard cosmological
framework, dark matter plays a fundamental role in the formation and
evolution of cosmic structures across a wide range of scales, from
sub-galactic systems to galaxy clusters \cite{24p5}. On galactic
scales, several independent observational probes, including rotation
curves, gravitational lensing, and dynamical measurements, provide
compelling evidence for the existence of extended mass distributions
beyond the observed baryonic component \cite{25p5, 26p5}. Among the
theoretical descriptions of such distributions, an Einstein cluster
composed of collisionless particles moving along circular orbits can
generate centrally concentrated dark matter profiles, thereby
modifying relativistic phenomena in galactic nuclei \cite{27p5}.
Furthermore, a covariant action formulated in terms of a vector
field has been developed to reproduce this configuration and
facilitate a systematic examination of its equilibrium and stability
properties \cite{28p5}. Recent investigations have also explored how
dark matter environments modify observable black hole signatures.
Studies involving generic halo configurations have revealed that the
presence of surrounding matter can alter black hole images and
gravitational-wave ringdown spectra, with the resulting
modifications depending on the underlying halo distribution
\cite{29p5}. In a related development, black hole solutions embedded
in Dekel-Zhao dark matter halos have been constructed, with
particular attention given to their geodesic structure,
gravitational lensing, and quasinormal-mode spectra \cite{30p5}.
Moreover, observational constraints obtained from the Event Horizon
Telescope have been employed to restrict the parameter space of
black holes surrounded by dark matter, including scenarios
incorporating a minimal length scale associated with the generalized
uncertainty principle \cite{31p5}.

Electromagnetic wave propagation in curved spacetime is an important
subject in gravitational physics, providing insight into the
interplay between field dynamics and spacetime geometry. Owing to
its linear and covariant nature, the electromagnetic field offers a
useful framework for investigating the effects of gravity on wave
propagation \cite{281p5}-\cite{285p5}. Studies of black hole
perturbations involving different spin fields, particularly
electromagnetic (spin-1) perturbations, have uncovered various
phenomena, including wave scattering, absorption, gray body factors,
and quasinormal modes, which reflect the underlying geometry and
boundary conditions of black hole spacetimes
\cite{286p5}-\cite{288p5}. Initial investigations of electromagnetic
wave scattering and absorption by Schwarzschild black holes
established the basis for understanding wave cross sections and
phase shifts in curved backgrounds \cite{289p5}. Subsequent research
has extensively explored electromagnetic quasinormal modes and gray
body factors in asymptotically flat, anti-de Sitter, and modified
gravitational theories, including higher-dimensional settings
\cite{286p5, 287p5, 2810p5, 2811p5}. Collectively, these studies
demonstrate that electromagnetic perturbations provide a valuable
means of examining strong gravitational fields and analyzing black
hole dynamics within the linear perturbation framework.

The Euler-Heisenberg (EH) effective Lagrangian describes nonlinear electromagnetic interactions generated by vacuum polarization in quantum electrodynamics \cite{HeisenbergEuler1936}. Coupling its weak-field expansion to gravity produces corrections to charged black-hole geometries and their extremality properties \cite{RuffiniWuXue2013}. The electrically charged EH-AdS solution and its extended thermodynamics have been studied in detail, including the first law, the Smarr relation, and the interpretation of the nonlinear coupling as a vacuum-polarization variable \cite{MagosBreton2020}. More recent work has constructed electric, magnetic, and dyonic branches directly in the physical electromagnetic invariant, including an exact electric solution \cite{LuoCaoChew2026}. An analytic dyonic family has also been obtained in a broader Einstein-EH setting for a specified range of nonlinear-coupling ratios \cite{LuoCaoChewDyonic2026}. The present calculation is restricted to the purely electric, first-order AdS branch; neither the existence of the electric EH branch nor its basic thermodynamic structure is claimed here as a new result.

{Several neighboring questions have been addressed, and they delimit the scope of the present calculation. The leading $r^{-6}$ correction to the EH-AdS lapse is already part of the background used in analyses of higher-order QED effects on its phase structure \cite{LiGuoLiang2022}; it is not claimed here as a new metric term. Optical signatures, shadows, and photon trajectories have been studied using the effective characteristic geometry of nonlinear electrodynamics \cite{Jafarzade2025}, while birefringence and electromagnetic quasinormal modes have been examined in the asymptotically flat EH solution \cite{BretonLopez2021}. Perturbations of external scalar and electromagnetic fields have also been calculated for magnetically charged, string-inspired EH black holes \cite{ZhangEtAl2025MasslessFields}. 

For AdS backgrounds, holographic Einstein-ring observables have been obtained using wave optics and boundary response methods \cite{BaruahPhukon2025Holographic,DengGuoZengWen2026}; these are not the observables calculated below.  Recent studies have examined the dynamical behavior, harmonic oscillations, thermodynamic phase transitions, and topological features of Frolov-AdS black holes surrounded by a string fluid, alongside the thermodynamic properties, stability, topological classification, and Hawking radiation sparsity of ModMax-AdS black holes within various non-extensive entropy frameworks \cite{35p5, 36p5}. A scalar-quasinormal-mode/thermodynamic relation has been studied in $F(R)$-EH gravity with positive curvature, and recently ones computes scalar QNMs along the near-extremal branch of electrically charged Einstein-EH-AdS black holes \cite{HouLeiGe2026PositiveCurvature,HouLeiGe2026AdS}. Coupled gravitational, dilaton, and electromagnetic QNMs have also been reported for magnetically charged dilaton-EH-AdS black holes \cite{Zhang2026TypeIIDilatonEHQNMs}.

These results make clear that a scalar potential or turning point alone is not a QNM calculation. The radial index introduced below is likewise a Liouville-coordinate diagnostic, not an invariant material index. In addition, the circular null orbits computed here belong to the background metric; they must not be identified with the characteristic rays of the nonlinear electromagnetic field, which are governed by an effective optical geometry \cite{Jafarzade2025}. 

A recent EH-AdS study with quintessence, dark matter, and a cloud of strings combines thermodynamic and radiative diagnostics, while generalized-entropy analyses address stable phases and Joule-Thomson inversion \cite{AhmedSilva2026EHAdS,SucuSakalli2026}. The supercritical EH-AdS phase structure has also been mapped using Lee-Yang singularities and Widom lines \cite{AwalPhukon2026Widom}. In the thermodynamic sector, EH-AdS systems have been considered as heat engines in the presence of additional matter fields \cite{MondalRoyDebnath2025}, and related nonlinear-electrodynamic AdS systems have been studied through isentropic processes \cite{AwalPhukon2026}. 

Rectangular heat engines and coupling-dependent efficiency trends are also known in rational nonlinear electrodynamics and in Gauss-Bonnet gravity coupled to nonlinear electrodynamics \cite{Kruglov2024HeatEngine,GuoMiao2023Heat}. Quantum-fluctuation corrections to EH-AdS thermodynamics and phase structure have also been considered \cite{BorahGogoiBhuyan2026}. The contribution pursued here is therefore not the metric correction, generic scalar-wave reduction, null-geodesic construction, or rectangular-cycle framework in isolation. It is the analytic intersection of the first-order EH weak-field condition with temperature and heat-capacity positivity, the resulting cycle-wide admissibility envelope, and the charge-response sign proved within that controlled set.}

The question addressed below is narrower. We ask whether the rectangular heat-engine parameter space can be restricted simultaneously by (i) the local weak-field condition required by the first-order EH expansion, (ii) positive Hawking temperature and positive isobaric heat capacity throughout the cycle, and (iii) a positive work output whose efficiency remains below an endpoint Carnot reference. The resulting inequalities lead to a joint admissibility domain. They also allow an analytic statement about the signs of the efficiency responses. In particular, once the weak-field expansion is required to remain controlled over the complete cycle, the charge dependence has a definite sign. This restriction is essential.

{The remainder of the paper is organized as follows. Section II fixes the $P$-framework conventions and derives the first-order electric branch. Section III examines curvature, extremality, and an independent exact-branch benchmark in the flat limit. Section IV treats the neutral scalar radial equation and its two complementary reductions. Section V derives the first-order background-metric null-orbit response. Section VI develops the extended thermodynamics, proves the efficiency-response relations, and determines the jointly admissible cycle domain. Appendices A-F provide the curvature and extremality algebra, scalar reductions, response proof, admissibility envelope, exact-branch matching, and null-orbit perturbation theory.}
\section{Electric EH-AdS branch in the \texorpdfstring{$P$}{P} framework}

We use signature $(-,+,+,+)$ and units $G=c=\hbar=k_{\rm B}=1$. The action is
\begin{equation}
I=\frac{1}{4\pi}\int \dd^4x\sqrt{-g}\left[\frac14(R-2\Lambda)+\mathcal L(\cF,\cG)\right],
\label{eq:action}
\end{equation}
where
\begin{equation}
\cF=\frac14F_{\mu\nu}F^{\mu\nu},\qquad
\cG=\frac14F_{\mu\nu}{}^\star F^{\mu\nu},
\label{eq:invariants}
\end{equation}
and
\begin{equation}
\mathcal L(\cF,\cG)=-\cF+\frac{b}{2}\cF^2+\frac{7b}{8}\cG^2.
\label{eq:EHlag}
\end{equation}
The plus sign in front of $\mathcal L$ in Eq.~(\ref{eq:action}) is required by the stated invariant convention: when $b=0$, the matter term is the standard Maxwell Lagrangian $-F_{\mu\nu}F^{\mu\nu}/4$. This sign is also the one consistent with the positive Maxwell energy density and the radial mass equation below. To compare normalizations with the exact electric formulation of Ref.~\cite{LuoCaoChew2026}, define the unscaled invariants $F=F_{\mu\nu}F^{\mu\nu}$ and $G=F_{\mu\nu}{}^\star F^{\mu\nu}$. The action can then be written as $I=(16\pi)^{-1}\int\sqrt{-g}[R-2\Lambda-\mathcal L_{\rm EH}]$, with $\mathcal L_{\rm EH}=F-\epsilon_F(F^2+7G^2/4)$ and $\epsilon_F=b/8$. This relation fixes the coupling conversion used in the independent flat-space benchmark in Sec.~III. We retain terms through $O(b)$ in the AdS background; all expressions derived from that truncated solution inherit this accuracy. The symbol $b$ is used consistently for the coupling in the manuscript.

The $P$ framework is defined by the conjugate tensor
\begin{align}
P_{\mu\nu}&=-\left(\mathcal L_{\cF}F_{\mu\nu}+\mathcal L_{\cG}{}^\star F_{\mu\nu}\right)\nonumber\\
&=(1-b\cF)F_{\mu\nu}-\frac{7b}{4}\cG\,{}^\star F_{\mu\nu}+O(b^2).
\label{eq:Ptensor}
\end{align}
with invariants
\begin{equation}
\cP=-\frac14P_{\mu\nu}P^{\mu\nu},\qquad
\cO=-\frac14P_{\mu\nu}{}^\star P^{\mu\nu}.
\label{eq:Pinvariants}
\end{equation}
The Legendre-transformed structural function is
\begin{equation}
\cH(\cP,\cO)=\cP-\frac b2\cP^2-\frac{7b}{8}\cO^2+O(b^2).
\label{eq:Hamiltonian}
\end{equation}
For a purely electric, static, spherically symmetric configuration, we choose the charge normalization such that $P^{tr}=Q/r^2$. Then $\cP=Q^2/(2r^4)$ and $\cO=0$. The radial Einstein equation gives
\begin{equation}
\frac{\dd m}{\dd r}=\frac{Q^2}{2r^2}-\frac{bQ^4}{8r^6}+\frac{\Lambda r^2}{2},
\label{eq:massfunction}
\end{equation}
where the integration constant is the ADM mass $M$. With
\begin{equation}
\dd s^2=-f(r)\dd t^2+\frac{\dd r^2}{f(r)}+r^2\dd\Omega_2^2,
\label{eq:metric}
\end{equation}
the lapse function becomes
\begin{equation}
f(r)=1-\frac{2M}{r}+\frac{Q^2}{r^2}-\frac{bQ^4}{20r^6}-\frac{\Lambda r^2}{3}+O(b^2).
\label{eq:lapse}
\end{equation}
For AdS, $\Lambda<0$ and $L^2=-3/\Lambda$. The expansion parameter controlling the nonlinear correction on this electric branch is
\begin{equation}
\epsEH(r)=\frac{bQ^2}{2r^4}.
\label{eq:epsilonEH}
\end{equation}
The condition $\epsEH\ll1$ must hold in the region where the truncated solution is used. It is not satisfied arbitrarily close to $r=0$; no conclusion about the singular core is inferred from this first-order expansion.

\section{Curvature and the extremal branch}

It is useful to split the lapse function as $f=f_0+bf_1+O(b^2)$, where
\begin{equation}
f_0=1-\frac{2M}{r}+\frac{Q^2}{r^2}-\frac{\Lambda r^2}{3},\qquad
f_1=-\frac{Q^4}{20r^6}.
\label{eq:f01}
\end{equation}
The Ricci scalar and Kretschmann invariant, evaluated consistently through first order, are
\begin{align}
R={}&4\Lambda+\frac{bQ^4}{r^8}+O(b^2),
\label{eq:Ricci}\\
K={}&\frac{48M^2}{r^6}-\frac{96MQ^2}{r^7}+\frac{56Q^4}{r^8}+\frac{8\Lambda^2}{3}\nonumber\\
&+bQ^4\left(\frac{112M}{5r^{11}}-\frac{152Q^2}{5r^{12}}+\frac{4\Lambda}{3r^8}\right)+O(b^2).
\label{eq:Kretschmann}
\end{align}
The Maxwell limit is recovered as $b\to0$. At large radius, $R\to4\Lambda$ and $K\to8\Lambda^2/3$, as required for asymptotically AdS spacetime. Both invariants diverge at the origin. Since the local expansion parameter also diverges there, this statement identifies the singularity of the perturbative metric but does not establish the behavior of a nonperturbative completion.

The outer horizon is the largest positive root of $f(r_+)=0$. An extremal solution has a double root, $f(r_e)=f'(r_e)=0$. Eliminating the mass gives
\begin{equation}
r_e^6-Q_e^2r_e^4+\frac{bQ_e^4}{4}-\Lambda r_e^8=0+O(b^2).
\label{eq:extremeq}
\end{equation}
Solving perturbatively at fixed $r_e$ yields
\begin{align}
Q_e^2={}&r_e^2-\Lambda r_e^4+\frac b4(1-\Lambda r_e^2)^2+O(b^2),
\label{eq:Qext}\\
M_e={}&r_e-\frac{2\Lambda r_e^3}{3}+\frac{b}{10r_e}(1-\Lambda r_e^2)^2+O(b^2).
\label{eq:Mext}
\end{align}
These are first-order shifts of the extremal branch, not exact all-orders relations. In the asymptotically flat limit, eliminating $r_e$ gives $Q_e/M=1+b/(40M^2)+O(b^2)$. The coefficient $b$ here and the parameter $a$ in Ref.~\cite{AnarboevKhasanovRayimbaevAhmedov2026} multiply the same $Q^4/r^6$ term in the metric; with this metric-level identification, our flat-space limit reproduces their extremal-charge correction. We use this as a consistency check, not as a new result. Substitution back into the truncated lapse gives residuals of order $b^2$, which provides a direct check of the expansion.

\subsection{Extremal shifts in terms of the local expansion parameter}

The extremal corrections can be expressed without carrying the coupling $b$ separately. Let $x=-\Lambda r_e^2\geq0$ for AdS, and define the local expansion parameter using the Maxwell-order extremal charge, $Q_{e,0}^2=r_e^2(1+x)$:
\begin{equation}
\epsilon_e=\frac{bQ_{e,0}^2}{2r_e^4}=\frac{b(1+x)}{2r_e^2}.
\label{eq:epsilon_ext}
\end{equation}
Writing $\delta Q_e^2=Q_e^2-Q_{e,0}^2$ and $\delta M_e=M_e-M_{e,0}$, Eqs.~(\ref{eq:Qext})-(\ref{eq:Mext}) give
\begin{equation}
\frac{\delta Q_e^2}{Q_{e,0}^2}=\frac{\epsilon_e}{2}+O(b^2),\qquad
\frac{\delta M_e}{M_{e,0}}=\epsilon_e\frac{1+x}{5(1+2x/3)}+O(b^2).
\label{eq:extremal_response}
\end{equation}
The fractional charge-squared shift is independent of the AdS curvature at fixed $\epsilon_e$; representative values are listed in Table~\ref{tab:extremal_response}. The fractional mass shift grows monotonically with $x$, since $\dd[(1+x)/(1+2x/3)]/\dd x>0$, and obeys $\epsilon_e/5\leq\delta M_e/M_{e,0}\leq3\epsilon_e/10$ for $x\geq0$. The upper value is approached in the large-$x$ limit. These relations provide a curvature-resolved normalization of the extremal correction; they do not extend the validity of the weak-field expansion beyond $\epsilon_e\ll1$.

\begin{figure}
\includegraphics[width=\columnwidth]{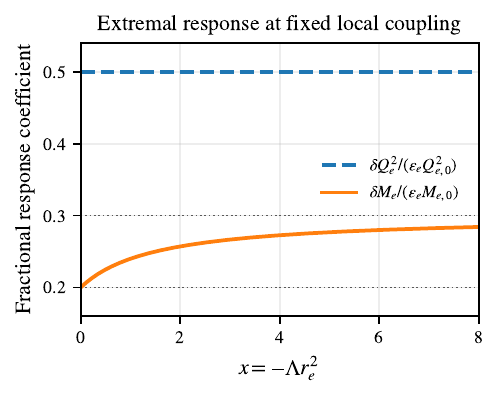}
\caption{Fractional extremal shifts at fixed local expansion parameter $\epsilon_e=0.05$. The charge-squared correction is independent of $x=-\Lambda r_e^2$, whereas the fractional mass correction increases from its asymptotically flat value toward its AdS large-$x$ limit. The curves represent first-order expressions only.}
\label{fig:extremal_response}
\end{figure}

\begin{table}
\caption{First-order fractional extremal shifts for $\epsilon_e=0.05$. The curvature variable is $x=-\Lambda r_e^2$; the charge-squared response is independent of $x$, while the mass response varies with the AdS curvature.}
\label{tab:extremal_response}
\begin{ruledtabular}
\begin{tabular}{ccc}
$x$ & $\delta Q_e^2/Q_{e,0}^2$ & $\delta M_e/M_{e,0}$\\
\hline
\midrule
0 & 0.02500 & 0.01000\\
1 & 0.02500 & 0.01200\\
2 & 0.02500 & 0.01286\\
5 & 0.02500 & 0.01385\\
\end{tabular}
\end{ruledtabular}
\end{table}

\begin{figure*}
\includegraphics[width=\textwidth]{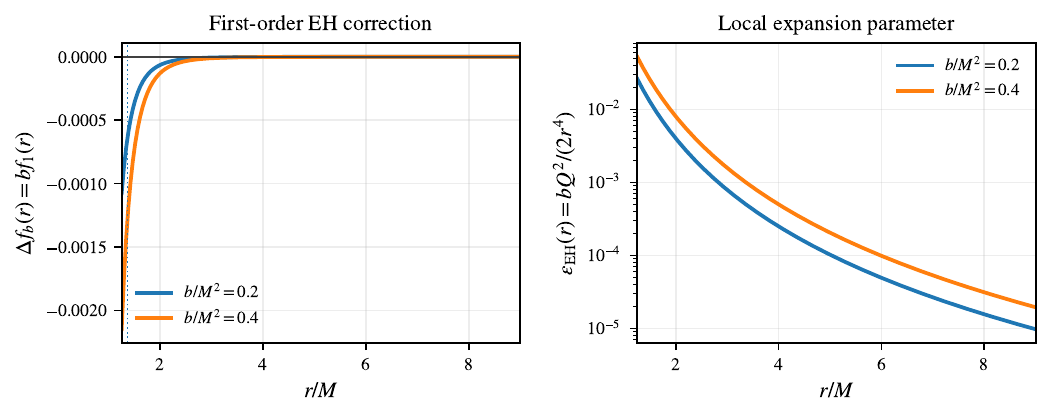}
\caption{First-order EH correction to the RN-AdS lapse and the local expansion parameter for $M=1$, $Q=0.8$, and $\Lambda=-0.2$. Vertical markers identify the outer-horizon radii for $b=0$, $0.2$, and $0.4$. The right panel shows that $\epsEH(r)$ decreases outside the horizon; the first-order treatment is controlled only where this quantity is small.}
\label{fig:geometry}
\end{figure*}

\begin{figure*}
\includegraphics[width=\textwidth]{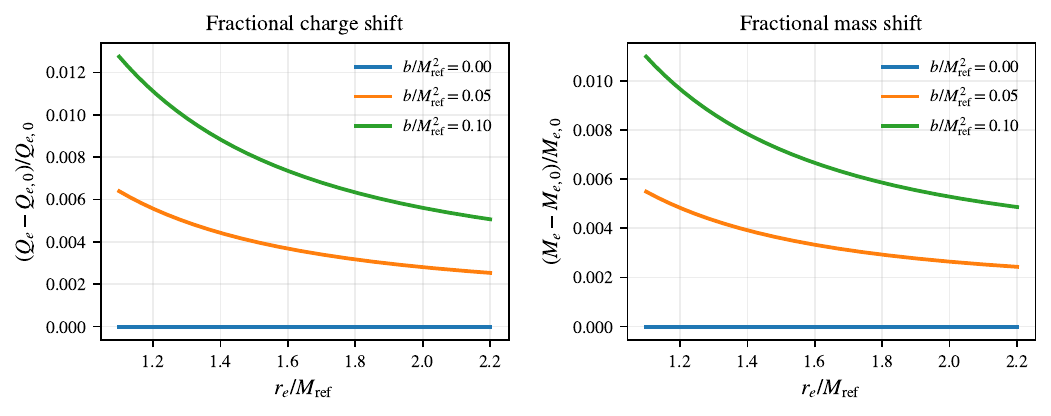}
\caption{Fractional first-order shifts of the extremal charge and mass as functions of the double-root radius for $\Lambda=-0.2$. The reference quantities $Q_{e,0}$ and $M_{e,0}$ are the Maxwell-order values at the same $r_e$. The fractional representation resolves the small coupling corrections that are nearly hidden in plots of the unshifted charges and masses.}
\label{fig:extremal}
\end{figure*}

\begin{table*}
\caption{Representative values on the first-order extremal branch for $\Lambda M_{\rm ref}^2=-0.2$. All dimensional entries are expressed in units of $M_{\rm ref}$; the last column is $|M_{\rm ref}f'(r_e)|$. The residuals obtained by substituting the perturbative values into $f(r_e)$ and $f'(r_e)$ scale as $O(b^2)$.}
\label{tab:extremality}
\begin{ruledtabular}
\begin{tabular}{ccccccc}
$r_e/M_{\rm ref}$ & $b/M_{\rm ref}^2$ & $Q_e/M_{\rm ref}$ & $M_e/M_{\rm ref}$ & $\epsEH(r_e)$ & $|f(r_e)|$ & $|M_{\rm ref}f'(r_e)|$\\
\hline
\midrule
1.2 & 0.00 & 1.361881 & 1.430400 & 0.000000 & $1.25\times10^{-16}$ & $3.61\times10^{-16}$\\
1.2 & 0.05 & 1.369473 & 1.437312 & 0.022361 & $6.48\times10^{-5}$ & $3.24\times10^{-4}$\\
1.6 & 0.05 & 1.974664 & 2.153278 & 0.014766 & $3.31\times10^{-5}$ & $1.24\times10^{-4}$\\
2.0 & 0.10 & 2.698333 & 3.082867 & 0.022500 & $9.16\times10^{-5}$ & $2.75\times10^{-4}$\\
\end{tabular}
\end{ruledtabular}
\end{table*}

\subsection{Independent exact-electric benchmark and truncation error}

The first-order AdS geometry can be checked independently in the asymptotically flat limit, where an exact purely electric solution of the same quartic EH effective Lagrangian is available in the physical electromagnetic invariant \cite{LuoCaoChew2026}. This comparison is not an exact AdS solution and does not extend the AdS calculation beyond $O(b)$. It tests whether the auxiliary-invariant expansion used here reproduces the exact electric branch in the limit where both formulations apply. With the convention conversion established below Eq.~(\ref{eq:EHlag}), the exact-branch parameter is $\epsilon_F=b/8$.

For $\Lambda=0$, the exact electric field $E=-V'(r)$ is the unique real solution of
\begin{equation}
4\epsilon_F E^3+E-\frac{Q}{r^2}=0,
\label{eq:exact_electric_cubic}
\end{equation}
and the mass function obeys
\begin{equation}
 m'(r)=\frac{r^2E^2}{2}\left(1+6\epsilon_FE^2\right).
\label{eq:exact_mass_derivative}
\end{equation}
The ADM-normalized exact lapse can be represented as
\begin{equation}
f_{\rm exact}(r)=1-\frac{2M}{r}+\frac{Q^2}{r^2}
+\frac{2}{r}\int_r^\infty\left[m'(s)-\frac{Q^2}{2s^2}\right]\dd s.
\label{eq:exact_lapse_integral}
\end{equation}
Expanding Eq.~(\ref{eq:exact_electric_cubic}) and substituting in Eq.~(\ref{eq:exact_mass_derivative}) gives
\begin{align}
E(r)&=\frac{Q}{r^2}-\frac{4\epsilon_FQ^3}{r^6}
+\frac{48\epsilon_F^2Q^5}{r^{10}}+O(\epsilon_F^3),\label{eq:exact_E_series}\\
m'(r)&=\frac{Q^2}{2r^2}-\frac{\epsilon_FQ^4}{r^6}
+\frac{8\epsilon_F^2Q^6}{r^{10}}+O(\epsilon_F^3).\label{eq:exact_m_series}
\end{align}
Consequently,
\begin{equation}
f_{\rm exact}=1-\frac{2M}{r}+\frac{Q^2}{r^2}
-\frac{bQ^4}{20r^6}+\frac{b^2Q^6}{36r^{10}}+O(b^3),
\label{eq:exact_f_series}
\end{equation}
where $b=8\epsilon_F$. The term linear in $b$ is precisely the $\Lambda\to0$ limit of Eq.~(\ref{eq:lapse}); the next term gives an independent estimate of the leading truncation error for this exact quartic EH model.

\begin{figure*}[t]
\includegraphics[width=\textwidth]{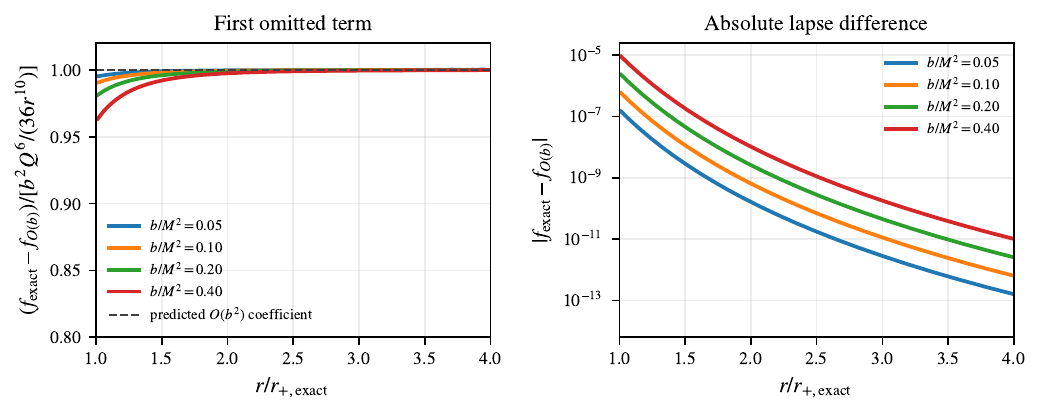}
\caption{Independent comparison of the first-order lapse with the exact purely electric EH branch at $\Lambda=0$, for $M=1$ and $Q=0.8$. The left panel divides the exact-minus-linear difference by the analytically predicted leading $O(b^2)$ term, $b^2Q^6/(36r^{10})$; the right panel shows the absolute difference. The calculation uses $\epsilon_F=b/8$ and the exterior interval $r\geq r_+^{\rm exact}+0.02M$.}
\label{fig:exact_branch}
\end{figure*}

We evaluated Eqs.~(\ref{eq:exact_electric_cubic})-(\ref{eq:exact_lapse_integral}) using the real Cardano branch and an ADM-normalized radial quadrature. For $M=1$, $Q=0.8$, and $b/M^2=0.05,0.10,0.20,0.40$, the outer-horizon difference between the exact and first-order metrics remains below $1.4\times10^{-5}$ in relative terms. Over $r\in[r_+^{\rm exact}+0.02M,8M]$, the exact-minus-linear lapse residual is described by the $b^2$ term in Eq.~(\ref{eq:exact_f_series}) to within $3.7\%$ at the largest coupling. The numerical values are listed in Table~\ref{tab:exactbranch}; the normalized residual is shown in Fig.~\ref{fig:exact_branch}. These figures quantify the truncation error for this asymptotically flat benchmark only; the same error estimate is not assumed to hold unchanged at finite negative $\Lambda$.

\begin{table*}[t]
\caption{Exact-branch validation at $\Lambda=0$, $M=1$, and $Q=0.8$. The coupling conversion is $\epsilon_F=b/8$. The last column gives the maximum relative deviation of the numerical exact-minus-linear lapse difference from the leading $O(b^2)$ term over $r\in[r_+^{\rm exact}+0.02M,8M]$.}
\label{tab:exactbranch}
\begin{ruledtabular}
\begin{tabular}{cccccc}
$b/M^2$ & $\epsilon_F/M^2$ & $r_+^{\rm exact}/M$ & $r_+^{O(b)}/M$ & $|\Delta r_+|/r_+^{\rm exact}$ & Max. deviation ($\%$)\\
\hline
\midrule
0.05 & 0.00625 & 1.60012980 & 1.60013015 & $2.19\times10^{-7}$ & 0.48\\
0.10 & 0.01250 & 1.60025880 & 1.60026019 & $8.72\times10^{-7}$ & 0.95\\
0.20 & 0.02500 & 1.60051442 & 1.60051993 & $3.45\times10^{-6}$ & 1.88\\
0.40 & 0.05000 & 1.60101653 & 1.60103807 & $1.35\times10^{-5}$ & 3.66\\
\end{tabular}
\end{ruledtabular}
\end{table*}

\section{Neutral scalar propagation}

We consider a neutral, minimally coupled, massless scalar test field, $\Box\Phi=0$. This is a spin-zero probe of the fixed geometry; it is not an electromagnetic perturbation of the EH field equations. With the separation
\begin{equation}
\Phi(t,r,\theta,\phi)=\e^{-\ii\omega t}Y_{\ell m}(\theta,\phi)\frac{\psi(r)}{r},
\label{eq:scalaransatz}
\end{equation}
and the tortoise coordinate $\dd r_*/\dd r=f^{-1}$, the radial equation takes the Schr\"odinger form
\begin{align}
\frac{\dd^2\psi}{\dd r_*^2}+\left[\omega^2-V_\ell(r)\right]\psi&=0,\nonumber\\
V_\ell(r)&=f(r)\left[\frac{\ell(\ell+1)}{r^2}+\frac{f'(r)}{r}\right].
\label{eq:KGtortoise}
\end{align}
Since $f=f_0+bf_1$, the potential is $V_\ell=V_{\ell,0}+bV_{\ell,1}+O(b^2)$, with
\begin{align}
V_{\ell,0}={}&f_0\left[\frac{\ell(\ell+1)}{r^2}+\frac{f_0'}{r}\right],
\label{eq:V0}\\
V_{\ell,1}={}&f_1\left[\frac{\ell(\ell+1)}{r^2}+\frac{f_0'}{r}\right]+\frac{f_0f_1'}{r}.
\label{eq:V1}
\end{align}
The radial wave number in tortoise coordinates is $k_*^2=\omega^2-V_\ell$. A turning point satisfies $V_\ell(r_t)=\omega^2$. This coefficient is a property of the separated scalar equation; it is not a material refractive index and should not be confused with the effective photon metric that arises in nonlinear electrodynamics.

For a nonextremal horizon, $f\to0$ and hence $V_\ell\to0$ as $r\to r_+$. The local solutions approach ingoing and outgoing plane waves in $r_*$. The asymptotic AdS region behaves differently from an asymptotically flat region. With $f\sim r^2/L^2$, one finds
\begin{equation}
V_\ell(r)=\frac{2r^2}{L^4}+\frac{\ell(\ell+1)+2}{L^2}+O(r^{-1}),\qquad r\to\infty.
\label{eq:VAdS}
\end{equation}
Thus $V_\ell$ diverges positively at the AdS boundary. For the standard normalizable massless scalar mode, the radial field behaves as $\Phi\sim r^{-3}$, or $\psi\sim r^{-2}$. The boundary is therefore reflecting under the usual normalizable boundary condition; an asymptotically flat outgoing-wave condition is not appropriate here.

\begin{figure*}
\includegraphics[width=\textwidth]{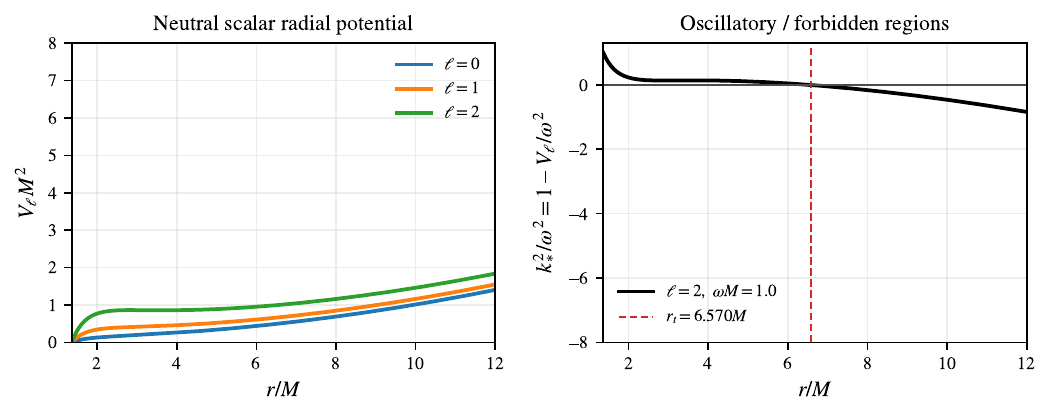}
\caption{Neutral massless scalar potential and normalized radial wave-number coefficient for $M=1$, $Q=0.8$, $\Lambda=-0.2$, $b=0.4$, and $\omega M=1$. The left panel shows the angular-momentum dependence of $V_\ell$; the right panel marks the turning point for $\ell=2$. The region with $k_*^2<0$ is radially evanescent in the separated scalar equation.}
\label{fig:scalar}
\end{figure*}

For $M=1$, $Q=0.8$, $\Lambda=-0.2$, $\ell=2$, and $\omega M=1$, the numerical potential has one exterior turning point near $r_t/M=6.570$ for the representative values $b/M^2=0$, $0.2$, and $0.4$. The corresponding horizon radii and local expansion parameters are listed in Table~\ref{tab:scalar}. The potential and radial wave-number coefficient are plotted in Fig.~\ref{fig:scalar}. We do not infer quasinormal frequencies or mode stability from this turning-point analysis.

\begin{table}
\caption{Outer horizon and scalar turning point for the parameter set used in Fig.~\ref{fig:scalar}. The calculation is for a neutral test scalar and uses the first-order potential.}
\label{tab:scalar}
\begin{ruledtabular}
\begin{tabular}{cccc}
$b/M^2$ & $r_+/M$ & $r_t/M$ & $\epsEH(r_+)$\\
\hline
\midrule
0.0 & 1.361673 & 6.570024 & 0.000000\\
0.2 & 1.362523 & 6.570023 & 0.018570\\
0.4 & 1.363367 & 6.570023 & 0.037047\\
\end{tabular}
\end{ruledtabular}
\end{table}

{\subsection{Radial Liouville form and effective-index diagnostic}}
\begingroup
The tortoise-coordinate equation above is the natural form for imposing ingoing horizon and normalizable AdS boundary conditions. A second reduction is useful when one wishes to inspect propagation directly as a function of the areal radius. Writing the separated scalar as $\Phi=e^{-i\omega t}Y_{\ell m}R_\ell(r)$, its radial function satisfies
\begin{equation}
R_\ell''+\left(\frac{2}{r}+\frac{f'}{f}\right)R_\ell'
+\left[\frac{\omega^2}{f^2}-\frac{\ell(\ell+1)}{r^2f}\right]R_\ell=0.
\label{eq:KG_areal_R}
\end{equation}
The first derivative is removed by the Liouville transformation $U_\ell=r\sqrt{f}\,R_\ell$. The resulting equation is
\begin{equation}
U_\ell''+\left[\frac{\omega^2}{f^2}-V_r(r)\right]U_\ell=0,
\label{eq:KG_areal_U}
\end{equation}
The reduced radial potential is
\begin{equation}
V_r=\frac{f''}{2f}-\frac{(f')^2}{4f^2}
+\frac{f'}{rf}+\frac{\ell(\ell+1)}{r^2f}.
\label{eq:Vr_areal}
\end{equation}
For a fixed nonzero frequency, this equation permits the definition
\begin{equation}
n_{\rm eff}^2(r,\omega)=\frac{1}{f^2}-\frac{V_r}{\omega^2},
\qquad k_r^2=\omega^2 n_{\rm eff}^2.
\label{eq:neff_areal}
\end{equation}
Here $k_r$ is the local radial wave-number coefficient in the areal-radius equation. The quantity $n_{\rm eff}$ is not an invariant refractive index: it depends on the radial coordinate and on the field redefinition used to remove the first derivative. It is a convenient diagnostic of the reduced scalar equation, not a constitutive property of the EH medium.

For a nonextremal horizon, set $x=r-r_+$ and $f=\kappa_+x+O(x^2)$, where $\kappa_+=f'(r_+)/2>0$. The dominant terms in Eq.~(\ref{eq:neff_areal}) give
\begin{equation}
n_{\rm eff}^2=\frac{1}{x^2}\left(\frac{1}{\kappa_+^2}
+\frac{1}{4\omega^2}\right)+O(x^{-1})>0
\quad (x\rightarrow0^+).
\label{eq:neff_horizon}
\end{equation}
At the AdS boundary, $f=r^2/L^2+O(1)$ and $V_r=2/r^2+O(r^{-4})$, so
\begin{equation}
n_{\rm eff}^2=-\frac{2}{\omega^2r^2}+O(r^{-4})<0
\quad (r\rightarrow\infty).
\label{eq:neff_boundary}
\end{equation}
Thus the areal-radius reduction has a positive near-horizon region and a negative asymptotic tail. This sign change is consistent with the local oscillatory/evanescent interpretation of Eq.~(\ref{eq:KG_areal_U}); it does not replace the tortoise-coordinate boundary-value problem. In particular, neither this index profile nor the turning point in Fig.~\ref{fig:scalar} supplies QNM frequencies. The profiles in Fig.~\ref{fig:areal_index} use the same background parameters as Fig.~\ref{fig:scalar} and show how the transition depends on $\ell$ and $\omega$.

\begin{figure*}[t]
\includegraphics[width=\textwidth]{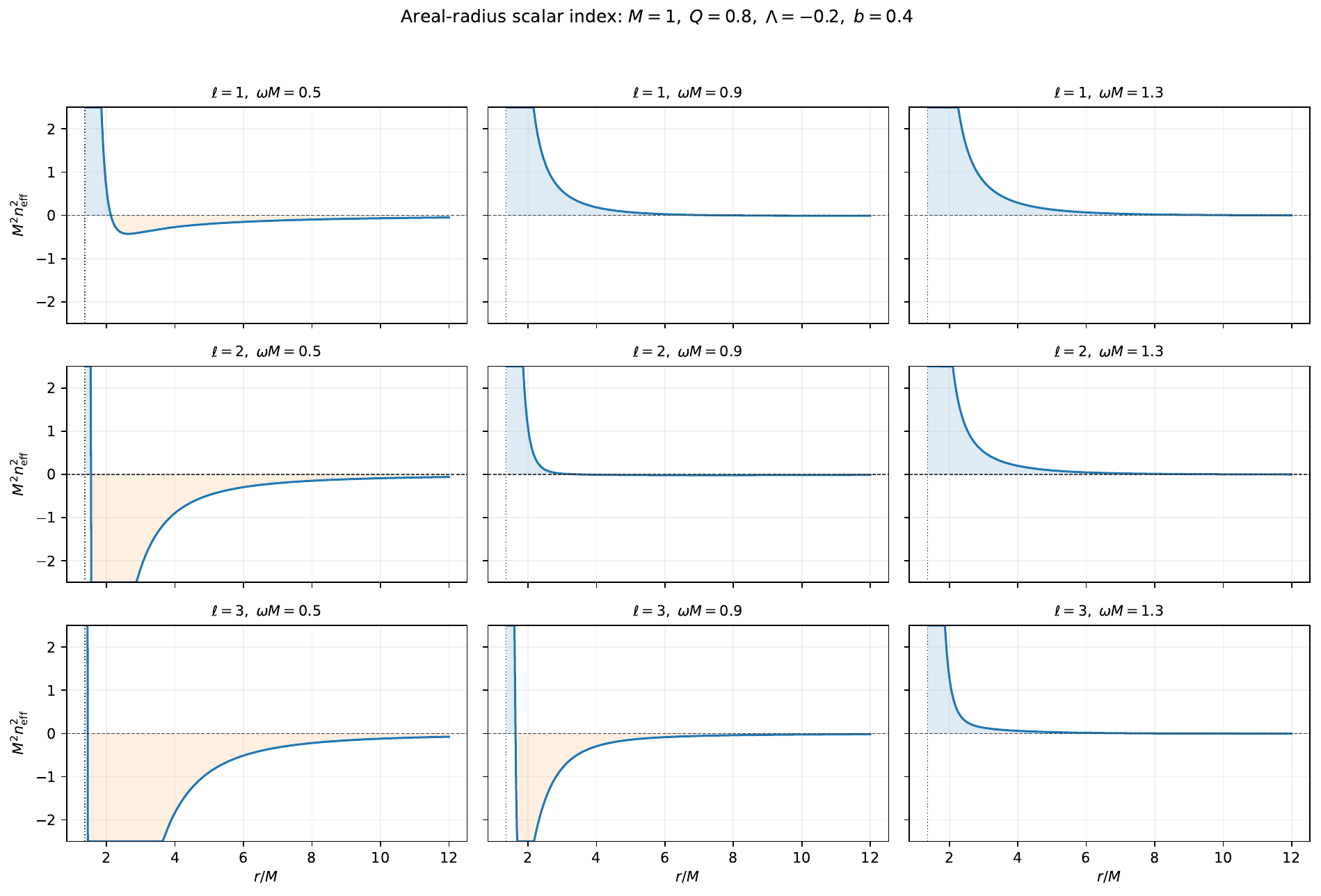}
\caption{{Squared effective index $n_{\rm eff}^2$ obtained from the areal-radius Liouville equation for $M=1$, $Q=0.8$, $\Lambda=-0.2$, and $b=0.4$. Rows correspond to $\ell=1,2,3$ and columns to $\omega M=0.5,0.9,1.3$. The near-horizon positive region and the asymptotic negative tail are properties of this coordinate-space scalar reduction; they are not the optical characteristics of nonlinear electromagnetic waves.}}
\label{fig:areal_index}
\end{figure*}
\endgroup

{\section{Background-metric null orbits and eikonal scales}}
\begingroup
The neutral scalar potential in Sec.~IV has a large-angular-momentum term proportional to $f/r^2$. Its exterior maximum is associated with the unstable circular null orbit of the background metric. We calculate that orbit as a geometric diagnostic. Because the matter sector is nonlinear electrodynamics, this background-metric orbit is not, in general, the characteristic ray followed by an electromagnetic disturbance; the latter is determined by the effective optical metric of the EH theory \cite{Jafarzade2025}. The present calculation is instead relevant to minimally coupled test fields whose principal part is governed by the spacetime metric.

For an equatorial null geodesic, the radial equation is $\dot r^2+L_z^2 f(r)/r^2=E^2$. A circular orbit at $r=r_c$ obeys
\begin{equation}
\frac{d}{dr}\left(\frac{f}{r^2}\right)_{r_c}=0,
\qquad r_cf'(r_c)-2f(r_c)=0.
\label{eq:null_orbit_condition}
\end{equation}
Using Eq.~(\ref{eq:lapse}), the cosmological-constant term cancels and the orbit radius satisfies
\begin{equation}
r_c^6-3Mr_c^5+2Q^2r_c^4-\frac{bQ^4}{5}=0+O(b^2).
\label{eq:null_orbit_polynomial}
\end{equation}
The outer Maxwell-order root is
\begin{equation}
r_0=\frac{3M+\sqrt{9M^2-8Q^2}}{2},
\label{eq:null_orbit_RN}
\end{equation}
and perturbation at fixed $M$ and $Q$ gives
\begin{equation}
r_c=r_0+br_1+O(b^2),\qquad
r_1=\frac{Q^4}{5r_0^4(2r_0-3M)}.
\label{eq:null_orbit_shift}
\end{equation}
For the outer RN root, $2r_0-3M>0$, so positive $b$ shifts this background-metric circular orbit outward at first order.

The coordinate-time angular frequency and Lyapunov exponent are
\begin{align}
\Omega_c&=\frac{\sqrt{f(r_c)}}{r_c},\\
\lambda_c&=\left[\frac{f(r_c)\left(2f(r_c)-r_c^2f''(r_c)\right)}
{2r_c^2}\right]^{1/2}.
\label{eq:null_orbit_observables}
\end{align}
To display their perturbative content, write $f=f_0+bf_1+O(b^2)$ as in Eq.~(\ref{eq:f01}), and define
\begin{align}
G_0(r)&=\frac{f_0(2f_0-r^2f_0'')}{2r^2},\\
G_1(r)&=\frac{f_1(2f_0-r^2f_0'')}{2r^2}
+\frac{f_0(2f_1-r^2f_1'')}{2r^2}.
\label{eq:null_orbit_G}
\end{align}
With $\Omega_0=\sqrt{f_0(r_0)}/r_0$ and $\lambda_0=\sqrt{G_0(r_0)}$, the first-order shifts are
\begin{align}
\Omega_c&=\Omega_0+b\Omega_1+O(b^2),\\
\Omega_1&=\frac{\Omega_0f_1(r_0)}{2f_0(r_0)},\\[2pt]
\lambda_c&=\lambda_0+b\lambda_1+O(b^2),\\
\lambda_1&=\frac{r_1G_0'(r_0)+G_1(r_0)}{2\lambda_0}.
\label{eq:null_orbit_response}
\end{align}
The shift of the orbit radius drops out of $\Omega_1$ because $d(\sqrt{f_0}/r)/dr$ vanishes at $r_0$. These formulae give the coordinate orbital and instability scales; they do not rely on fitting numerical data.

At large angular momentum, the leading scalar potential is $V_\ell\simeq\ell(\ell+1)f/r^2$. Its barrier maximum is therefore associated with $r_c$, and the corresponding local barrier-top scale is
\begin{equation}
\omega_{\rm top}\simeq\sqrt{\ell(\ell+1)}\,\Omega_c
\simeq\left(\ell+\frac12\right)\Omega_c,
\qquad \ell\gg1.
\label{eq:eikonal_local_scale}
\end{equation}
This is a geometric-optics scale, not a calculated QNM frequency. The familiar null-orbit/QNM relation was established for asymptotically flat geometries and cannot simply be transferred to AdS, where the reflecting boundary condition enters the spectral problem \cite{Cardoso2009GeodesicQNM}. Recent calculations of scalar QNMs on the near-extremal electric EH-AdS branch make this distinction especially relevant \cite{HouLeiGe2026AdS}.

Table~\ref{tab:null_orbit} and Fig.~\ref{fig:null_orbit_shift} show the first-order results for $M=1$, $\Lambda=-0.2$, $Q=0.2,0.5,0.8$, and $b=0,0.1,0.2$. For these samples, the largest horizon value of the EH expansion parameter is $1.86\times10^{-2}$. The first-order shifts are small in this domain; no universal bound on $b$ is inferred from these examples.

\begin{table*}[t]
\centering
\footnotesize
\setlength{\tabcolsep}{5pt}
\caption{{Outer horizon and background-metric null-orbit diagnostics for $M=1$ and $\Lambda=-0.2$. The orbit root is selected outside the event horizon. Frequencies are measured with respect to the coordinate time $t$. The final column gives $\epsilon_{\rm EH}(r_+)$; all entries are evaluated to first order in $b$.}}
\label{tab:null_orbit}
\begin{tabular*}{\textwidth}{@{\extracolsep{\fill}}ccccccc}
\hline\hline
$Q$ & $b$ & $r_+$ & $r_c$ & $\Omega_c$ & $\lambda_c$ & $\epsilon_{\rm EH}(r_+)$\\
\hline
\midrule
0.2 & 0.0 & 1.667115 & 2.973092 & 0.322810 & 0.321346 & 0.000000\\
0.2 & 0.1 & 1.667116 & 2.973092 & 0.322810 & 0.321346 & 0.000259\\
0.2 & 0.2 & 1.667116 & 2.973092 & 0.322810 & 0.321346 & 0.000518\\
0.5 & 0.0 & 1.579155 & 2.822876 & 0.327391 & 0.316954 & 0.000000\\
0.5 & 0.1 & 1.579178 & 2.822883 & 0.327391 & 0.316956 & 0.002010\\
0.5 & 0.2 & 1.579201 & 2.822891 & 0.327391 & 0.316958 & 0.004020\\
0.8 & 0.0 & 1.361673 & 2.484886 & 0.339198 & 0.302001 & 0.000000\\
0.8 & 0.1 & 1.362100 & 2.484995 & 0.339196 & 0.302036 & 0.009308\\
0.8 & 0.2 & 1.362526 & 2.485104 & 0.339194 & 0.302070 & 0.018616\\
\hline\hline
\end{tabular*}
\end{table*}

\begin{figure*}[t]
\includegraphics[width=\textwidth]{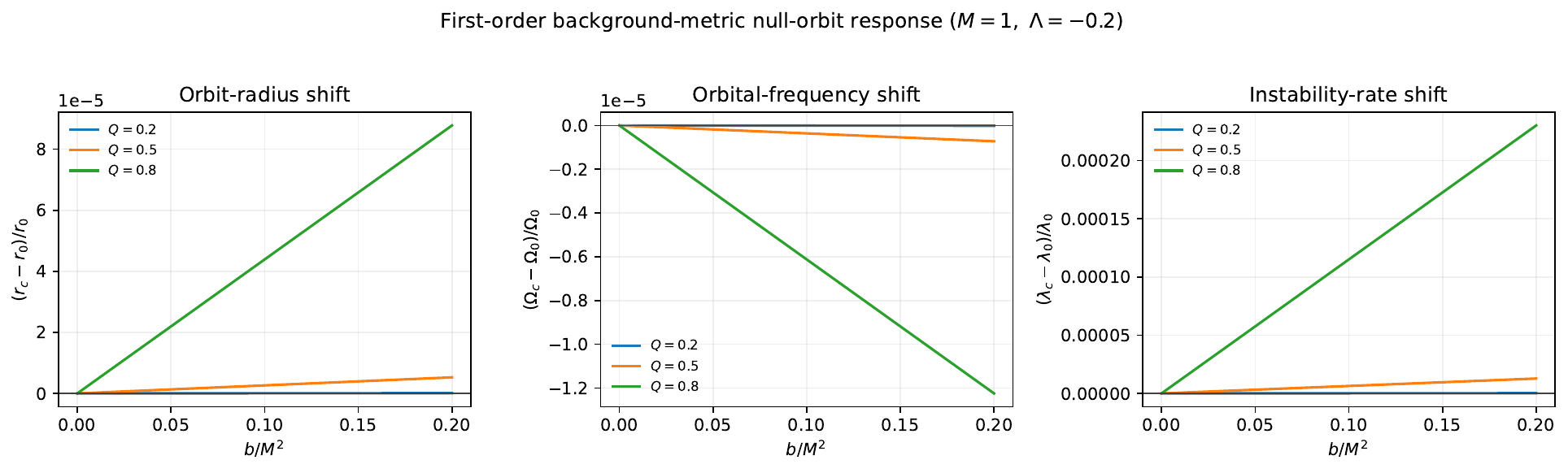}
\caption{{Fractional first-order shifts of the background-metric circular-null-orbit radius, coordinate angular frequency, and Lyapunov exponent for $M=1$, $\Lambda=-0.2$, and three electric charges. The curves are analytic $O(b)$ responses, normalized to the corresponding Maxwell values. They are not electromagnetic shadow predictions or AdS quasinormal frequencies.}}
\label{fig:null_orbit_shift}
\end{figure*}
\endgroup
\vspace{10pt}
\section{Extended thermodynamics and heat-engine response}

The area-entropy relation and the identification of the Hawking temperature with surface gravity provide the semiclassical thermodynamic basis \cite{Bekenstein1973,BardeenCarterHawking1973,Hawking1975}. In extended phase space, the cosmological constant is treated as pressure, $P=-\Lambda/(8\pi)>0$; this framework and its $P$-$V$ criticality are reviewed in Refs.~\cite{KubiznakMann2012,Johnson2014}. The black-hole mass is then interpreted as enthalpy. Solving $f(r_+)=0$ gives
\begin{equation}
M(r_+,P,Q,b)=\frac{r_+}{2}+\frac{Q^2}{2r_+}-\frac{bQ^4}{40r_+^5}+\frac{4\pi P r_+^3}{3}.
\label{eq:enthalpy_r}
\end{equation}
With $S=\pi r_+^2$, this becomes
\begin{equation}
M(S,P,Q,b)=\frac{\sqrt S}{2\sqrt\pi}+\frac{\sqrt\pi Q^2}{2\sqrt S}-\frac{b\pi^{5/2}Q^4}{40S^{5/2}}+\frac{4PS^{3/2}}{3\sqrt\pi}.
\label{eq:enthalpy_S}
\end{equation}
The thermodynamic quantities obtained by differentiation are
\begin{align}
T={}&\left(\frac{\partial M}{\partial S}\right)_{P,Q,b}
=\frac{2P\sqrt S}{\sqrt\pi}+\frac{b\pi^{5/2}Q^4}{16S^{7/2}}\nonumber\\
&-\frac{\sqrt\pi Q^2}{4S^{3/2}}+\frac{1}{4\sqrt{\pi S}},
\label{eq:temperature}\\
V={}&\left(\frac{\partial M}{\partial P}\right)_{S,Q,b}
=\frac{4S^{3/2}}{3\sqrt\pi},
\label{eq:volume}\\
\Phi={}&\left(\frac{\partial M}{\partial Q}\right)_{S,P,b}
=\frac{\sqrt\pi Q}{\sqrt S}-\frac{b\pi^{5/2}Q^3}{10S^{5/2}},
\label{eq:potential}\\
\mathcal B={}&\left(\frac{\partial M}{\partial b}\right)_{S,P,Q}
=-\frac{\pi^{5/2}Q^4}{40S^{5/2}}.
\label{eq:Bpotential}
\end{align}
The first law and Smarr relation therefore read
\begin{align}
\dd M&=T\dd S+\Phi\dd Q+V\dd P+\mathcal B\dd b,
\label{eq:firstlaw}\\
M&=2TS-2PV+\Phi Q+2b\mathcal B.
\label{eq:Smarr}
\end{align}
The $b$-conjugate term is required when the nonlinear coupling is varied. It represents the response of the enthalpy to that coupling. The constant-pressure heat capacity is
\begin{equation}
C_P=T\left(\frac{\partial S}{\partial T}\right)_{P,Q,b}
=\frac{T}{(\partial T/\partial S)_{P,Q,b}},\qquad C_V=0,
\label{eq:heatcapacity}
\end{equation}
where
\begin{equation}
\frac{\partial T}{\partial S}=\frac{P}{\sqrt{\pi S}}+\frac{3\sqrt\pi Q^2}{8S^{5/2}}-\frac{7b\pi^{5/2}Q^4}{32S^{9/2}}-\frac{1}{8\sqrt\pi S^{3/2}}.
\label{eq:dTdS}
\end{equation}
Since $V$ is a monotonic function of $S$, an isochoric variation has $\dd S=0$ and thus $C_V=0$. This fact does not make the rectangular cycle a Carnot cycle; the two cycles have different paths and different heat exchanges.

\subsection{Rectangular cycle and analytic response relations}

We consider the rectangular path $1\to2\to3\to4\to1$ in the $P$-$V$ plane, with $S_2>S_1>0$ and $P_1>P_4>0$. The upper isobar is traversed from $S_1$ to $S_2$ and the lower one in the reverse direction. The net work is
\begin{equation}
W=(P_1-P_4)\Delta V,\qquad
\Delta V=\frac{4}{3\sqrt\pi}(S_2^{3/2}-S_1^{3/2}).
\label{eq:work}
\end{equation}
The heat absorbed along the upper isobar and the heat rejected along the lower isobar are
\begin{align}
Q_H&=M(S_2,P_1,Q,b)-M(S_1,P_1,Q,b),\\
Q_C&=M(S_2,P_4,Q,b)-M(S_1,P_4,Q,b).
\label{eq:QHQC}
\end{align}
These definitions satisfy $Q_H-Q_C=W$ identically. The engine efficiency is
\begin{equation}
\eta=\frac{W}{Q_H}=1-\frac{Q_C}{Q_H}.
\label{eq:efficiency}
\end{equation}
We restrict attention to points for which $T>0$, $C_P>0$, and $Q_H>W>0$. If $\partial T/\partial S>0$ along both isobars, the minimum and maximum temperatures of the rectangle occur at $(S_1,P_4)$ and $(S_2,P_1)$, respectively. We use
\begin{equation}
\eta_C^{\rm(end)}=1-\frac{T(S_1,P_4,Q,b)}{T(S_2,P_1,Q,b)}
\label{eq:Carnot}
\end{equation}
as an endpoint Carnot reference. It is not the efficiency of the rectangular path itself.

A useful feature of this cycle is that its parameter responses can be determined analytically. Define the positive quantities
\begin{align}
A&=\frac{\sqrt\pi}{2}\left(S_1^{-1/2}-S_2^{-1/2}\right),\\
B&=\frac{\pi^{5/2}}{40}\left(S_1^{-5/2}-S_2^{-5/2}\right).
\label{eq:AB}
\end{align}
The charge- and coupling-dependent part of the upper-isobar heat is $-AQ^2+bBQ^4$. Differentiation gives
\begin{align}
\frac{\partial Q_H}{\partial Q^2}&=-A+2bBQ^2,
\label{eq:dQHdQ}\\
\frac{\partial Q_H}{\partial b}&=BQ^4>0.
\label{eq:dQHdb}
\end{align}
Because $W$ does not depend on $b$ or $Q$, these relations imply
\begin{equation}
\frac{\partial\eta}{\partial b}=-\frac{WBQ^4}{Q_H^2}<0,
\qquad
\frac{\partial\eta}{\partial Q^2}=-\frac{W}{Q_H^2}\left(-A+2bBQ^2\right).
\label{eq:detadbQ}
\end{equation}
The pressure responses are
\begin{equation}
\frac{\partial\eta}{\partial P_1}=\frac{\Delta V}{Q_H}(1-\eta)>0,
\qquad
\frac{\partial\eta}{\partial P_4}=-\frac{\Delta V}{Q_H}<0,
\label{eq:detadP}
\end{equation}
provided $0<\eta<1$. Thus increasing the upper pressure raises the efficiency, increasing the lower pressure lowers it, and increasing $b$ suppresses it.

The sign of the charge response is not fixed by Eq.~(\ref{eq:detadbQ}) alone. It becomes fixed when the effective-theory expansion is controlled throughout the cycle. Since $r_+^2=S/\pi$, the largest value of $\epsEH$ on the rectangle occurs at $S=S_1$:
\begin{equation}
\epsEH^{\rm max}=\frac{b\pi^2Q^2}{2S_1^2}.
\label{eq:epsmax}
\end{equation}
Impose the operational condition $\epsEH^{\rm max}\leq\epsilon_*$. Then
\begin{align}
\frac{2bBQ^2}{A}&\leq\frac{\epsilon_*}{5}\left(1+z+z^2+z^3+z^4\right)<\epsilon_*,\\
z&=\sqrt{\frac{S_1}{S_2}}<1.
\label{eq:chargebound}
\end{align}
For $0<\epsilon_*<1$, this gives $\partial Q_H/\partial Q^2<0$ and hence
\begin{equation}
{\frac{\partial\eta}{\partial Q^2}>0}
\label{eq:charge_theorem}
\end{equation}
throughout the controlled, positive-work domain. The result is a statement about this first-order branch and this rectangular cycle under the stated weak-field condition. It does not imply the same charge trend outside the controlled expansion or for other cycles.

\subsection{Joint effective-theory and thermodynamic admissibility}

We now require the cycle to satisfy the weak-field condition, positive temperature, and positive heat capacity at every point along both isobars. For a fixed $Q>0$, the weak-field condition gives the upper limit
\begin{equation}
b\leq b_{\rm EFT}(Q)=\frac{2\epsilon_*S_1^2}{\pi^2Q^2}.
\label{eq:bEFT}
\end{equation}
The heat-capacity condition admits a finite-candidate analytic form. Since $\partial T/\partial S$ increases with $P$, it is sufficient to impose it on the lower isobar $P=P_4$. Multiplying Eq.~(\ref{eq:dTdS}) by the positive factor $32\sqrt\pi S^{9/2}$ shows that $\partial T/\partial S>0$ is equivalent to
\begin{equation}
32P_4S^4+12\pi Q^2S^2-4S^3-7b\pi^3Q^4>0.
\label{eq:cp_polynomial}
\end{equation}
Consequently, define
\begin{equation}
\mathscr B(S;Q)=\frac{32P_4S^4+12\pi Q^2S^2-4S^3}{7\pi^3Q^4}.
\label{eq:BcapS}
\end{equation}
The minimum of $\mathscr B$ on $[S_1,S_2]$ occurs at an endpoint or at an interior stationary point. The latter obeys
\begin{equation}
32P_4S^2-3S+6\pi Q^2=0,
\qquad
S_\pm=\frac{3\pm\sqrt{9-768\pi P_4Q^2}}{64P_4},
\label{eq:stationary_S}
\end{equation}
when the discriminant is nonnegative. Thus, with $\mathcal C_Q=\{S_1,S_2\}\cup\{S_\pm:S_\pm\in(S_1,S_2)\}$, we have the exact first-order upper bound
\begin{equation}
b<b_{C_P}(Q)=\min_{S\in\mathcal C_Q}\mathscr B(S;Q),
\label{eq:bCP}
\end{equation}
provided this minimum is positive. This replaces a minimization over a sampled entropy interval by a check at a finite, analytically specified set of points.

Moreover, if $\partial T/\partial S>0$ on both isobars, the minimum temperature on the rectangle is attained at $(S_1,P_4)$. Writing $T_0(S,P,Q)=T(S,P,Q,0)$, positivity of the temperature is therefore equivalent to
\begin{equation}
T_0(S_1,P_4,Q)+b\frac{\pi^{5/2}Q^4}{16S_1^{7/2}}>0.
\label{eq:bT}
\end{equation}
Equivalently, the lower edge is $b_T(Q)=\max\{0,-16S_1^{7/2}T_0(S_1,P_4,Q)/(\pi^{5/2}Q^4)\}$, with the endpoint $b=0$ included only when $T_0(S_1,P_4,Q)>0$. The controlled strip is therefore characterized by $0\leq b\leq b_{\rm EFT}(Q)$, $b<b_{C_P}(Q)$, and Eq.~(\ref{eq:bT}). For $P_1>P_4$ and $S_2>S_1$, these conditions also imply $Q_C>0$ and $W>0$. Since the heat absorbed and rejected are integrals of the temperature over the same entropy interval, the bounds $T_C\leq T(S,P_4)$ and $T(S,P_1)\leq T_H$ imply $Q_C/Q_H\geq T_C/T_H$, hence $0<\eta<\eta_C^{\rm(end)}<1$. The Carnot comparison is thus a consequence of the monotonic-temperature conditions, and is retained in the numerical scan as an independent consistency check.

\begin{figure*}
\includegraphics[width=0.9\textwidth]{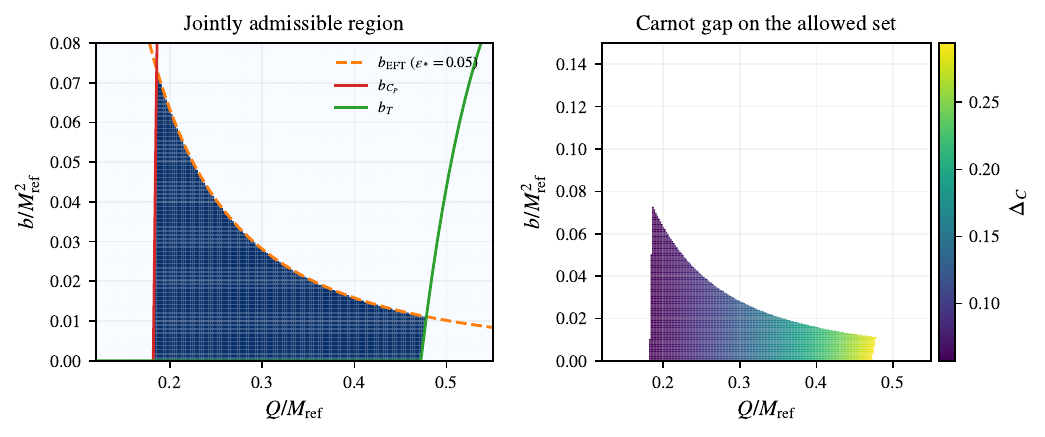}
\caption{Jointly admissible $(Q,b)$ region for the rectangular cycle. The left panel shows the intersection of the weak-field, heat-capacity, temperature, positive-work, and Carnot conditions. The right panel gives the endpoint Carnot gap only on the accepted set. The value $\epsilon_*=0.05$ is an operational truncation tolerance, not a universal bound.}
\label{fig:domain}
\end{figure*}

For the domain map we introduce a fixed reference length $M_{\rm ref}=1$; it is not the enthalpy $M(S,P,Q,b)$, which varies along the cycle. We quote dimensionless variables $s_i=S_i/M_{\rm ref}^2$, $p_i=P_iM_{\rm ref}^2$, $q=Q/M_{\rm ref}$, and $\beta=b/M_{\rm ref}^2$. The numerical choices are $(s_1,s_2,p_1,p_4)=(0.5,1.5,0.4,0.1)$ and $\epsilon_*=0.05$. The independent validation grid contains some charge values, some coupling values, and some entropy samples on each isobar. A separate fine sampling of the analytic boundary uses charge values; every plotted point is retained only when all inequalities above hold. The fine-sampled projections are approximately
\begin{equation}
0.1821\lesssim Q/M_{\rm ref}\lesssim0.4780,\qquad 0\leq b/M_{\rm ref}^2\lesssim0.07338.
\label{eq:domainrange}
\end{equation}
The independent coarse grid gives $0.1825\lesssim Q/M_{\rm ref}\lesssim0.4777$ and $b/M_{\rm ref}^2\lesssim0.0727$; its slightly narrower projections reflect the finite mesh. The quoted intervals are projections of the allowed set and do not mean that every pair in their rectangular product is admissible. Figure~\ref{fig:domain} displays the actual two-dimensional set and the Carnot gap on that set. The pressure values used here refer to the extended phase-space cycle; the fixed-$\Lambda$ geometry and scalar examples in Secs.~III-IV are separate benchmark calculations.

\begin{figure*}
\includegraphics[width=0.9\textwidth]{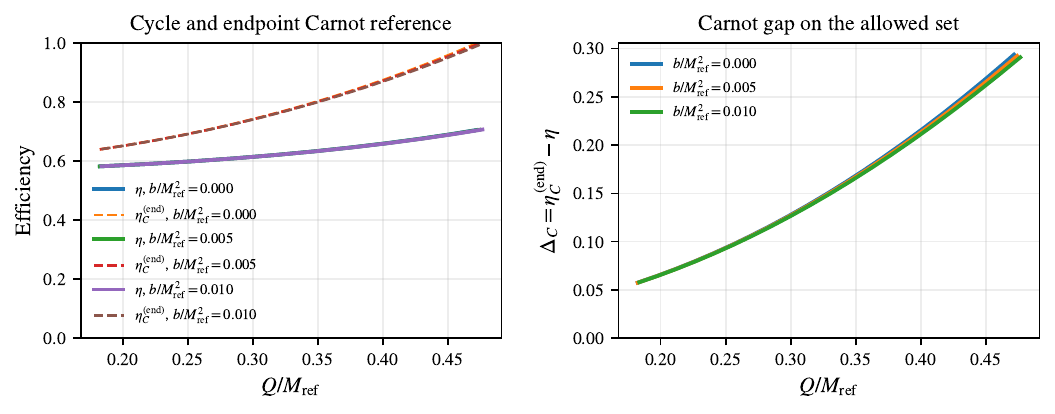}
\caption{Rectangular-cycle efficiency and endpoint Carnot reference for $S_1=0.5$, $S_2=1.5$, $P_1=0.4$, and $P_4=0.1$. Curves are masked wherever the positive-temperature, positive-heat-capacity, positive-work, Carnot, or $\epsilon_* =0.05$ conditions fail.}
\label{fig:engine}
\end{figure*}

\begin{figure*}[!t]
\includegraphics[width=0.9\textwidth]{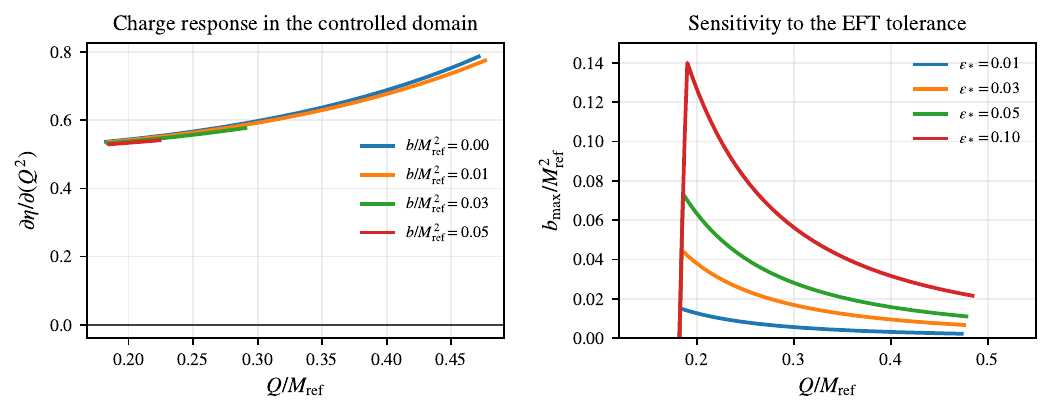}
\caption{Left: analytic charge derivative of the rectangular-cycle efficiency, evaluated only on the controlled domain. Right: sensitivity of the upper coupling envelope to the operational tolerance $\epsilon_*$; the admissible domain expands as the tolerance is relaxed.}
\label{fig:response}
\end{figure*}

\begin{table*}
\caption{Selected points in the jointly admissible domain. The numerical values use $(s_1,s_2,p_1,p_4)=(0.5,1.5,0.4,0.1)$. The columns report $M_{\rm ref}T_{\min}$, $C_{P,\min}/M_{\rm ref}^2$, $Q_H/M_{\rm ref}$, and $W/M_{\rm ref}$; minima are taken along both isobars. Here $\Delta_C=\eta_C^{\rm(end)}-\eta$.}
\label{tab:cycle}
\begin{ruledtabular}
\begin{tabular}{ccccccccc}
$Q/M_{\rm ref}$ & $b/M_{\rm ref}^2$ & $M_{\rm ref}T_{\min}$ & $C_{P,\min}/M_{\rm ref}^2$ & $\epsEH^{\max}$ & $Q_H/M_{\rm ref}$ & $W/M_{\rm ref}$ & $\eta$ & $\Delta_C$\\
\hline
\midrule
0.20 & 0.00 & 0.22913 & 1.73464 & 0.00000 & 0.57124 & 0.33480 & 0.58610 & 0.06584\\
0.20 & 0.05 & 0.23012 & 1.78406 & 0.03948 & 0.57143 & 0.33480 & 0.58591 & 0.06454\\
0.30 & 0.02 & 0.16847 & 0.82305 & 0.03553 & 0.54513 & 0.33480 & 0.61417 & 0.12516\\
0.40 & 0.01 & 0.08190 & 0.17813 & 0.03158 & 0.50827 & 0.33480 & 0.65872 & 0.21117\\
0.45 & 0.01 & 0.03054 & 0.05037 & 0.03997 & 0.48611 & 0.33480 & 0.68874 & 0.26195\\
\end{tabular}
\end{ruledtabular}
\end{table*}

\begin{table}
\caption{Sensitivity of the projected admissible domain to the operational weak-field tolerance. The charge projections and maximum coupling are read from points sampling of the analytic envelope, in units of $M_{\rm ref}$. These are numerical projections, not rigorously optimized continuum extrema.}
\label{tab:tolerance}
\begin{ruledtabular}
\begin{tabular}{cccc}
$\epsilon_*$ & $(Q/M_{\rm ref})_{\min}$ & $(Q/M_{\rm ref})_{\max}$ & $(b/M_{\rm ref}^2)_{\max}$\\
\hline
\midrule
0.01 & 0.1821 & 0.4732 & 0.0152\\
0.03 & 0.1821 & 0.4756 & 0.0447\\
0.05 & 0.1821 & 0.4780 & 0.0734\\
0.10 & 0.1821 & 0.4842 & 0.1400\\
\end{tabular}
\end{ruledtabular}
\end{table}

\section{Conclusions}

We have examined the electrically charged EH-AdS branch with a consistent first-order expansion in the nonlinear coupling. With signature $(-,+,+,+)$, the action normalization is fixed by requiring the $b\to0$ limit to recover the standard Einstein-Maxwell theory; the resulting constitutive relation and radial mass equation reproduce the RN charge term with positive energy density. The analysis separates the perturbative geometry, a neutral scalar test field, and a specified rectangular heat-engine cycle. None of these calculations is used to infer electromagnetic birefringence, a quasinormal spectrum, or the behavior of the strong-field core.

The geometric results are the first-order Ricci and Kretschmann invariants and the shifts of the extremal charge and mass at fixed double-root radius. At fixed local expansion parameter $\epsilon_e$, the fractional charge-squared shift is $\epsilon_e/2$ and is independent of $x=-\Lambda r_e^2$ at this order. The fractional mass shift is $\epsilon_e(1+x)/[5(1+2x/3)]$; it increases monotonically from $\epsilon_e/5$ in the flat limit toward $3\epsilon_e/10$ for large $x$. The flat extremal-charge limit agrees with the result reported in Ref.~\cite{AnarboevKhasanovRayimbaevAhmedov2026}; this agreement is a consistency check rather than a separate novelty claim. Curvature invariants approach their AdS values at large radius and diverge at the center, where the local expansion parameter is no longer small.

A further validation is obtained by matching the action normalization to the exact purely electric EH branch in the physical invariant. The conversion is $b=8\epsilon_F$. In the asymptotically flat limit, the exact branch reproduces the linear term $-bQ^4/(20r^6)$ and predicts the leading omitted correction $+b^2Q^6/(36r^{10})$. For $M=1$, $Q=0.8$, and $0.05\leq b/M^2\leq0.4$, the relative outer-horizon mismatch between the exact and first-order solutions is at most $1.35\times10^{-5}$, while the numerical exterior lapse residual follows the predicted $O(b^2)$ term with a maximum relative deviation of $3.7\%$ over the interval stated in Sec.~III. This is a benchmark of the weak-coupling truncation in the flat limit; it does not supply an exact AdS completion.

{A complementary areal-radius Liouville reduction gives an effective-index profile whose positive near-horizon and negative asymptotic regions follow from the local expansions; because this index depends on the chosen radial reduction, it is used only as a scalar-wave diagnostic. The background-metric circular-null orbit also admits an analytic $O(b)$ displacement, with corresponding coordinate-time orbital and instability scales. These geometric quantities are not identified with the electromagnetic characteristic rays of EH theory, and the barrier-top scale is not treated as an AdS QNM frequency.} For the neutral massless scalar, the separated radial potential vanishes at a nonextremal horizon and grows at the AdS boundary. The normalizable branch behaves as $R_\ell\sim r^{-3}$, corresponding to a reflecting boundary condition. The example with $M=1$, $Q=0.8$, $\Lambda=-0.2$, $\ell=2$, and $\omega M=1$ has one exterior turning point near $6.570M$. This identifies an oscillatory-to-evanescent transition in the test-field radial equation; it does not determine quasinormal frequencies, greybody factors, or coupled gravitational-electromagnetic stability.

The extended thermodynamic construction includes the coupling conjugate $\mathcal B$ in both the first law and the Smarr relation. On the positive-work domain, the efficiency obeys $\partial\eta/\partial P_1>0$, $\partial\eta/\partial P_4<0$, and $\partial\eta/\partial b<0$. The charge derivative has a definite positive sign only after the local EH expansion is bounded over the full cycle; under $0<\epsilon_*<1$, we prove $\partial\eta/\partial Q^2>0$. This sign theorem is restricted to the first-order branch and the rectangular path considered here.

The principal thermodynamic result is the analytic envelope of the jointly admissible cycle domain. Positivity of $C_P$ is equivalent to positivity of a quartic polynomial in the entropy variable. Its minimum is attained at one of the two endpoints or at one of at most two explicitly known interior stationary points. Once this condition is satisfied, $T$ increases with entropy and pressure, so its minimum over the rectangle occurs at $(S_1,P_4)$. Positivity of the heat exchanges and the endpoint Carnot inequality then follow from the same monotonicity. For $(S_1,S_2,P_1,P_4)=(0.5,1.5,0.4,0.1)$ and $\epsilon_*=0.05$, the analytic envelope gives the projections $0.1821\lesssim Q/M_{\rm ref}\lesssim0.4780$ and $b/M_{\rm ref}^2\lesssim0.07338$. A $221\times241$ independent scan is consistent with the analytic boundary at its mesh resolution; the maximum difference between the finite-candidate heat-capacity bound and a $20001$-point entropy scan is $2.5\times10^{-9}$. The cycle energy-balance residual is below $3\times10^{-16}$. These bounds depend on the cycle and the chosen operational tolerance; they are not universal limits or observational constraints on the EH coupling.

Four extensions follow directly from the present results. First, the exact electric construction should be extended to $\Lambda<0$ by solving the coupled field equations with AdS boundary conditions; this would test whether the flat-space $O(b^2)$ error estimate remains uniform in curvature. Second, the neutral scalar calculation should be replaced, when the relevant question is photon propagation, by the characteristic cones and coupled perturbation equations of the nonlinear electromagnetic theory. Third, the single tolerance $\epsilon_*$ should be replaced by an operator-by-operator validity criterion incorporating the QED cutoff and higher-order terms in the effective action. Fourth, the analytic admissibility construction can be generalized to dyonic or rotating backgrounds, but only after their field equations, conserved charges, and thermodynamic variables are fixed. These projects would extend the present controlled calculation without conflating test-field propagation with electromagnetic dynamics or a first-order background with an exact solution.

\appendix
\section{Curvature invariants and the first-order extremal expansion}

This appendix records the algebra used for the curvature and extremality formulae in Sec.~III. The aim is to retain only terms linear in $b$, because the metric itself is known only to that order. Write $f=f_0+bf_1$ with $f_0$ and $f_1$ given in Eq.~(\ref{eq:f01}). For a metric of the form in Eq.~(\ref{eq:metric}), the curvature scalar can be reduced to
\begin{equation}
R=-f''-\frac{4f'}{r}+\frac{2(1-f)}{r^2},
\label{eq:Rformula}
\end{equation}
and the Kretschmann invariant to
\begin{equation}
K=(f'')^2+\frac{4(f')^2}{r^2}+\frac{4(1-f)^2}{r^4}.
\label{eq:Kformula}
\end{equation}
Substituting the perturbative lapse and discarding all terms of order $b^2$ gives Eqs.~(\ref{eq:Ricci}) and (\ref{eq:Kretschmann}). In particular, products of two first-order corrections must not be retained in $K$.

For the extremal branch, insert $f(r_e)=0$ and $f'(r_e)=0$ into Eq.~(\ref{eq:lapse}). Eliminating $M_e$ gives Eq.~(\ref{eq:extremeq}). Set $Q_e^2=q_0+bq_1+O(b^2)$ and $M_e=m_0+bm_1+O(b^2)$. At zeroth order, $q_0=r_e^2-\Lambda r_e^4$ and $m_0=r_e-2\Lambda r_e^3/3$. The coefficients at first order are $q_1=(1-\Lambda r_e^2)^2/4$ and $m_1=(1-\Lambda r_e^2)^2/(10r_e)$, yielding Eqs.~(\ref{eq:Qext}) and (\ref{eq:Mext}). This procedure fixes the expansion point and avoids solving a higher-order polynomial generated by treating the truncated lapse as exact.

To obtain the response form in Sec.~III, define $x=-\Lambda r_e^2$ and use the Maxwell-order charge $Q_{e,0}^2=r_e^2(1+x)$ in the local expansion parameter. Then $\epsilon_e=b(1+x)/(2r_e^2)$. The first-order shifts are $\delta Q_e^2=b(1+x)^2/4$ and $\delta M_e=b(1+x)^2/(10r_e)$. Dividing by $Q_{e,0}^2$ and $M_{e,0}=r_e(1+2x/3)$ gives Eq.~(\ref{eq:extremal_response}). The flat-space result follows at $x=0$ and agrees with Ref.~\cite{AnarboevKhasanovRayimbaevAhmedov2026}.

\section{Reduction of the scalar equation and AdS boundary behavior}

This appendix gives the radial reduction used in Sec.~IV and specifies the boundary behavior. Starting from $\Box\Phi=0$ in the metric (\ref{eq:metric}), insert the separation ansatz (\ref{eq:scalaransatz}). The radial function $R_\ell=\psi/r$ obeys
\begin{equation}
\frac{1}{r^2}\frac{\dd}{\dd r}\left(r^2f\frac{\dd R_\ell}{\dd r}\right)
+\left(\frac{\omega^2}{f}-\frac{\ell(\ell+1)}{r^2}\right)R_\ell=0.
\label{eq:KG_r}
\end{equation}
Using $\dd r_*/\dd r=f^{-1}$ and $R_\ell=\psi/r$ converts this equation to Eq.~(\ref{eq:KGtortoise}). Expanding the potential gives Eqs.~(\ref{eq:V0}) and (\ref{eq:V1}).

Near a nonextremal horizon, $f\simeq f'(r_+)(r-r_+)$ and $r_*\to-\infty$, while $V_\ell\to0$. The local solutions are $\psi\sim\e^{\pm\ii\omega r_*}$. At the AdS boundary, $r_*\simeq-L^2/r$ and Eq.~(\ref{eq:VAdS}) gives $V_\ell\simeq2/r_*^2+[\ell(\ell+1)+2]/L^2+\cdots$. For a massless scalar in four-dimensional AdS, the normalizable radial branch is $R_\ell\sim r^{-3}$, hence $\psi\sim r^{-2}$. These asymptotics are the basis for the boundary statement in Sec.~IV; they do not by themselves determine the quasinormal spectrum.

\section{Proof of the analytic heat-engine response bounds}

This appendix proves the response statements used in Sec.~V. With $\Delta V$ defined in Eq.~(\ref{eq:work}), the upper-isobar heat can be written as
\begin{equation}
Q_H=C(P_1,S_1,S_2)+P_1\Delta V-AQ^2+bBQ^4,
\label{eq:QHdecomp}
\end{equation}
where $A$ and $B$ are defined in Eq.~(\ref{eq:AB}) and $C$ is independent of $P_1$, $Q$, and $b$. Since $W=(P_1-P_4)\Delta V$, differentiation of $\eta=W/Q_H$ gives Eqs.~(\ref{eq:detadbQ}) and (\ref{eq:detadP}).

It remains to establish the charge sign in the weak-field domain. From Eq.~(\ref{eq:epsmax}), $bQ^2\leq2\epsilon_*S_1^2/\pi^2$. With $z=\sqrt{S_1/S_2}\in(0,1)$, the definitions of $A$ and $B$ yield
\begin{equation}
\frac{4S_1^2B}{\pi^2A}=\frac15\frac{1-z^5}{1-z}
=\frac15(1+z+z^2+z^3+z^4)<1.
\label{eq:ABineq}
\end{equation}
Consequently,
\begin{equation}
\frac{2bBQ^2}{A}\leq\epsilon_*\frac{4S_1^2B}{\pi^2A}<\epsilon_*<1,
\end{equation}
so $-A+2bBQ^2<0$. Equation~(\ref{eq:detadbQ}) then gives $\partial\eta/\partial Q^2>0$ whenever $W>0$ and $Q_H>0$. This completes the proof.

\section{Analytic envelope of the thermodynamic admissibility domain}

This appendix derives the finite-candidate boundary used in Sec.~V and explains why the dense numerical scan is a validation step rather than the definition of the admissible set. The derivation assumes $Q>0$, $P_1>P_4>0$, $S_2>S_1>0$, fixed $Q$ and $b$ along the cycle, and the first-order thermodynamic functions obtained from the enthalpy in Eq.~(\ref{eq:enthalpy_S}).

From Eq.~(\ref{eq:dTdS}), positivity of $\partial T/\partial S$ is equivalent to Eq.~(\ref{eq:cp_polynomial}). The coefficient of $P$ is positive, so the smallest value of $\partial T/\partial S$ occurs on the lower isobar $P_4$. For fixed $Q$, the critical coupling at a given entropy is $\mathscr B(S;Q)$ in Eq.~(\ref{eq:BcapS}). Differentiating gives
\begin{equation}
\frac{\partial\mathscr B}{\partial S}
=\frac{4S\left(32P_4S^2-3S+6\pi Q^2\right)}{7\pi^3Q^4}.
\label{eq:dBcapdS}
\end{equation}
Since $S>0$, all interior stationary points are exactly the roots in Eq.~(\ref{eq:stationary_S}). A continuous function on a closed interval attains its minimum at an endpoint or an interior stationary point; therefore Eq.~(\ref{eq:bCP}) is exact within the first-order model. If the discriminant is negative, only $S_1$ and $S_2$ need to be tested. If the discriminant is nonnegative, each root is included only when it lies strictly inside the entropy interval.

Next, $\partial T/\partial P=2\sqrt{S/\pi}>0$, while $\partial T/\partial S>0$ throughout the admissible strip. Hence the minimum temperature on the rectangular cycle is attained at $(S_1,P_4)$. This proves that Eq.~(\ref{eq:bT}) is necessary and sufficient for $T>0$ everywhere once the heat-capacity inequality is imposed. The lower isobar then has positive heat rejection,
\begin{equation}
Q_C=\int_{S_1}^{S_2}T(S,P_4,Q,b)\,dS>0,
\label{eq:QCintegral}
\end{equation}
while the pressure-volume work is $W=(P_1-P_4)\Delta V>0$. The identity $Q_H-Q_C=W$ gives $Q_H>W>0$ and $0<\eta<1$.

Finally, monotonicity of the temperature on each isobar gives $T_C\leq T(S,P_4)$ and $T(S,P_1)\leq T_H$, where $T_C=T(S_1,P_4)$ and $T_H=T(S_2,P_1)$. Integration over the common entropy interval yields
\begin{equation}
Q_C\geq T_C(S_2-S_1),\qquad
Q_H\leq T_H(S_2-S_1),
\end{equation}
and therefore $Q_C/Q_H\geq T_C/T_H$. Thus $\eta\leq1-T_C/T_H=\eta_C^{\rm(end)}$. The inequality is strict for the non-degenerate cycles considered here. The weak-field bound supplies the remaining upper edge $b_{\rm EFT}(Q)$; intersecting these bounds gives the analytic strip mapped in Fig.~\ref{fig:domain}. The discrete scan evaluates the full thermodynamic functions on a finite mesh and checks that this analytic construction is respected.

\section{Exact electric branch and numerical matching procedure}

This appendix derives the flat-space benchmark used in Sec.~III and records the numerical representation employed to avoid cancellation errors. The purpose is to compare the $O(b)$ $P$-framework lapse with the exact electric solution of the same quartic EH effective Lagrangian, not to assume that the exact solution remains available at finite $\Lambda$.

With $F=F_{\mu\nu}F^{\mu\nu}$ and $G=F_{\mu\nu}{}^\star F^{\mu\nu}$, the corrected action in Sec.~II becomes
\begin{equation}
I=\frac{1}{16\pi}\int\dd^4x\sqrt{-g}
\left[R-2\Lambda-\left(F-\frac{b}{8}F^2-\frac{7b}{32}G^2\right)\right].
\label{eq:exact_action_map}
\end{equation}
Thus it has the normalization of Ref.~\cite{LuoCaoChew2026} with $\epsilon_F=b/8$. In the purely electric sector, $G=0$, and the exact field equation is Eq.~(\ref{eq:exact_electric_cubic}). Its real branch can be written as
\begin{equation}
E(u)=\frac{1}{\sqrt{3\epsilon_F}}
\sinh\left[\frac13\operatorname{arsinh}
\left(3\sqrt{3\epsilon_F}\,Q u^2\right)\right],
\qquad u=\frac1r,
\label{eq:exact_E_cardano}
\end{equation}
for $\epsilon_F>0$, with the continuous Maxwell limit $E=Qu^2$ as $\epsilon_F\to0$. This is the unique real root because the derivative of $4\epsilon_FE^3+E$ is positive for real $E$ when $\epsilon_F>0$.

The ADM mass condition gives Eq.~(\ref{eq:exact_lapse_integral}). To evaluate its tail integral without subtracting nearly equal terms, use the cubic relation $Qu^2=E(1+4\epsilon_FE^2)$ in the mass equation. It follows that
\begin{equation}
m'(r)-\frac{Q^2}{2r^2}
=-\frac{\epsilon_FE^4}{u^2}
-\frac{8\epsilon_F^2E^6}{u^2}.
\label{eq:exact_mass_difference}
\end{equation}
Changing variables from $s$ to $u=1/s$ then yields the numerically stable expression
\begin{equation}
I(r)=-\int_0^{1/r}
\frac{\epsilon_FE(u)^4+8\epsilon_F^2E(u)^6}{u^4}\,\dd u.
\label{eq:exact_tail_u}
\end{equation}
The integrand is regular at the lower endpoint because $E(u)=Qu^2+O(u^6)$. We evaluate Eq.~(\ref{eq:exact_tail_u}) by adaptive Gauss-Kronrod quadrature and locate the outer horizon by a bracketed root finder. The first-order comparison uses the same $M$ and $Q$ and the lapse truncated at $O(b)$.

Expanding Eq.~(\ref{eq:exact_E_cardano}) gives Eq.~(\ref{eq:exact_E_series}); substituting into the mass equation gives Eq.~(\ref{eq:exact_m_series}). Integration with the ADM boundary condition produces Eq.~(\ref{eq:exact_f_series}). Therefore the difference between the exact and first-order lapses must begin with $b^2Q^6/(36r^{10})$.

{\section{First-order circular-null-orbit expansion}}
\begingroup
For $f=f_0+bf_1+O(b^2)$, define $F(r,b)=rf'(r)-2f(r)$. The Maxwell-order circular orbit satisfies $F(r_0,0)=0$. Expanding $F(r_0+br_1,b)=0$ gives
\begin{equation}
r_1=-\frac{r_0f_1'(r_0)-2f_1(r_0)}{r_0f_0''(r_0)-f_0'(r_0)}.
\label{eq:app_null_r1_general}
\end{equation}
With $f_1=-Q^4/(20r^6)$ and the outer RN root in Eq.~(\ref{eq:null_orbit_RN}), Eq.~(\ref{eq:app_null_r1_general}) reduces to Eq.~(\ref{eq:null_orbit_shift}). The orbital frequency follows by expanding $\Omega(r,b)=\sqrt{f(r,b)}/r$ at the perturbed extremum. Since $\partial_r\Omega(r_0,0)=0$, its first-order coefficient is $\partial_b\Omega(r_0,0)$, yielding the expression in Eq.~(\ref{eq:null_orbit_response}). For the Lyapunov exponent, write $\lambda_c^2=G(r_c,b)$ and expand $G$ to obtain $\lambda_1=[r_1G_0'(r_0)+G_1(r_0)]/(2\lambda_0)$. This derivation is valid away from a degenerate orbit where $\lambda_0=0$; the parameter samples in Sec.~V are nondegenerate.
\endgroup

\section*{Acknowledgments}
AI-assisted writing statement. AI-assisted tools were used during manuscript preparation for language editing and \LaTeX\ support. The authors reviewed the final manuscript and take responsibility for its technical content, numerical results, references, and conclusions.

\end{document}